\documentclass[fleqn,usenatbib]{mnras}

\usepackage{newtxtext,newtxmath}

\usepackage[T1]{fontenc}

\DeclareRobustCommand{\VAN}[3]{#2}
\let\VANthebibliography\thebibliography
\def\thebibliography{\DeclareRobustCommand{\VAN}[3]{##3}\VANthebibliography}

\usepackage{graphicx}	
\usepackage{amsmath}	

\newcommand{\be}{\begin{equation}}
\newcommand{\ee}{\end{equation}}
\newcommand{\beqa}{\begin{eqnarray}}
\newcommand{\eeqa}{\end{eqnarray}}
\newcommand{\nn}{\nonumber}

\def\CD {{\cal D}}
\def\CE {{\cal E}}

\def\CN {{\cal N}}

\def\CR {{\cal R}}
\def\CS {{\cal S}}

\title[Absorption of Gravitons by Hydrogen Clouds]{ Absorption of Gravitons by Hydrogen Clouds }

\author[G. K. Savvidy]{
George K. Savvidy, \thanks{E-mail: savvidy@inp.demokritos.gr}
\\
INPP, National Centre for Scientific Research "Demokritos", Agia Paraskevi, Athens 15341, Greece\\
}

\date{Accepted XXX. Received YYY; in original form ZZZ}

\pubyear{2015}

\begin{document}
\label{firstpage}
\pagerange{\pageref{firstpage}--\pageref{lastpage}}
\maketitle

\begin{abstract}
We obtained general expressions for emission and absorption rates of gravitons by the hydrogen atoms. The absorption rate of gravitons by the hydrogen atoms  is proportional to the large number of atoms in the interstellar/intergalactic media and to the graviton energy density in space regions. We defined the ratio of photon spectral luminosities that is sensitive to the absorption of gravitons by the hydrogen atoms.  The ratio is defined in a way that maximally exposes the fundamental difference in the physical nature of photons and gravitons – their helicity, which is h=1 for the photons and h=2 for the gravitons. It is sensitive to any sources of gravitational radiation and provides a possible method for measuring their intensities.  We extended the Gunn-Peterson optical depth to the case of propagation of the gravitational radiation through the intergalactic hydrogen gas by introducing and calculating the gravitational depth that measures the gravitational radiation. 
\end{abstract}




\section{Introduction}

In a series of publications  \cite{Weinberg:1964kqu, Weinberg:1964ew, Weinberg:1965nx, Weinberg:1965rz}  and  \cite{Gould} estimated the power of the thermal gravitational radiation generated by the Sun (or a typical star) through the scattering of electrons $ee$  and protons  $ep$  in a completely ionised hydrogen plasma at the core of the Sun. A recent comprehensive  analysis of the gravitational emission of the Sun defines partial contributions from the photon-production,  $ee$ bremsstrahlung,  $ep$ bremsstrahlung,   $eHe$ bremsstrahlung and the emission induced by  the   hydrodynamical fluctuations  \cite{Garcia-Cely:2024ujr}.  {\it The graviton frequencies form a continuous spectrum in a wide energy interval $ 0.66 eV <  \varepsilon_{g}   < 658.26 eV$ well overlapping with the resonance frequencies of the hydrogen atom.}  The total power of the graviton radiation generated by the Sun  is estimated at
\beqa\label{sumlumin}
L_g  \approx   1.3 \times 10^{15} erg/sec,  
\eeqa
or about $10^{24}$ gravitons per second, with the energy in the $keV$ range.  The solar radiation produces a flux of gravitons on the Earth surface and the  absorption rate  of gravitons to the $3d$ state is
 \beqa\label{abs13}
 \CD_g(1s \rightarrow 3d) =  \frac{81  }{512}   \frac{G \pi^2}{c^2} 
\eeqa
and has the value $ \CD_g(1s \rightarrow 3d) \approx 1.16 \times 10^{-28}~ \frac{cm}{gram}$. The absorption  rate of gravitons by a cloud of $N_{1s}$ hydrogen atoms that are in the $\vert 1s\rangle$ state will be  
\beqa\label{absorategrav}
 (Rate~1s \rightarrow 3d)_{g} = \frac{81  }{512}   \frac{G \pi^2}{c^2} ~ N_{1s}~U_g(\omega_{31}) ~,   
\eeqa
where  $U_g(\omega)$ is the spectral energy density of gravitons.  On the surface of the Earth  the  absorption rate (\ref{absorategrav}) by $10^6 gram$ of hydrogen atoms from the Sun  (\ref{sumlumin}) would  be 
\beqa\label{groundbased}
 (Rate~1s \rightarrow 3d)_{g}  =   \Big(\frac{mass~of~HI}{10^6 gram}\Big) \times 5.82 \times 10^{-38}  sec^{-1}. 
\eeqa
 A hydrogen detector that has the mass of the Earth  would provide the counting rate of $3.5  \times 10^{-16}$ per second, that is,  dozens of gravitons per billions of years \cite{ Dyson:2013hbl}.    Therefore it seems hopeless to detect absorption of gravitons with ground-based detectors due to the small values of $L_g$    and the transition rate (\ref{groundbased}).

Still, there are sources of gravitons that are stronger than the Sun, namely hot white dwarfs at the beginning of their lives and hot neutron stars  \cite{Gould}. The  luminosities of a typical white dwarf and a typical neutron star can be respectively $10^4$ and $10^{10}$  times the solar luminosity $L_g$.  There may exist  other sources of gravitational radiation that are discussed in the literature \cite{Grishchuk_1989, PhysRevLett.110.071105,Dyson:2013hbl, Aggarwal_2025} including the primordial thermal plasma \cite{Ghiglieri_2015, Ringwald_2021} and  stochastic gravitational background \cite{Hellings_1983ApJ, Agazie_2023}.   

 The problem  of graviton detection by ground-based detectors was discussed in the literature by  \cite{Boughn:2006st, Dyson:2013hbl} and recently by  \cite{ Tobar:2023ksi, Marletto:2017kzi, Tobar:2023ksi, Carney:2024dsj,  Manikandan:2025qgv}. These investigations are concerned with a construction of sensitive ground-based  detectors that would be able to capture gravitons from in-falling  gravitational waves \cite{Tobar:2023ksi}.

Currently, the observational knowledge of the background energy density of gravitons in different regions of the Universe, $U_g(\omega)$, is limited, and here we will consider its value as an unknown quantity that should be determined  by independent astrophysical observations.  Therefore, as an alternative to the construction of sensitive ground-based  detectors, one can suggest a method for detecting the excess in the ratio $\CR$ of the photon luminosities that can be sensitive to the absorption of the gravitational radiation in the vast amount  of hydrogen atoms scattered in the interstellar and intergalactic clouds.  

 The  spontaneous radiation rate  \cite{Weinberg:1972kfs,Rothman:2006fp}
 \beqa\label{spontaneous1}
\CS_g(3d \rightarrow 1s)=    \frac{1}{180}  \frac{G m^2}{  \hbar c } \Big(\frac{ e^2}{ \hbar c} \Big)^4 \Big( \frac{m e^4}{2  \hbar^3} \Big),  
\eeqa
has a fixed value independent of the environment  and is of order $ \CS_g(3d \rightarrow 1s) \approx 5.7 \times 10^{-40} \sec^{-1}$, while the stimulated absorption rate (\ref{absorategrav}) is amplified  proportionally to the number of hydrogen atoms $N_{1s}$  in  an interstellar/intergalactic cloud and  to the spectral energy density $U_g(\omega)$ of gravitons.  These quantities can be large due to the fact that in the interstellar and intergalactic media  there are giant halos  containing a vast amount of hydrogen  atoms \cite{GunnPeterson1965,Peebles1969ApJ,Becker2001,Fan2006, Oh2005, Dyson2020,Bunker2023}  and due to the  alternative  sources of gravitons \cite{Ghiglieri_2015, Ringwald_2021, Grishchuk_1989, PhysRevLett.110.071105, Dyson:2013hbl}.  
 
 The recent JWST spectroscopic observations  detected the most distant galaxies at $z \approx 11-13$ and  the properties of the neutral, pristine hydrogen HI gas that is surrounding  the first galaxies. The presence of a copious amount of pristine HI gas was discovered by measuring  the  strong Lyman Ly$\alpha$ emission and  absorption line in a large spectroscopic sample of star-forming galaxies  with the JWST infrared telescope \cite{Bunker2023, Kashino_2023,  heintz2023,     2024ApJ...962...24S, 2025A&A...693A..60H,    ning2026}.  

\section{Detecting traces of  graviton absorption}

\begin{figure}
 \centering
\includegraphics[angle=0,width=8.5cm]{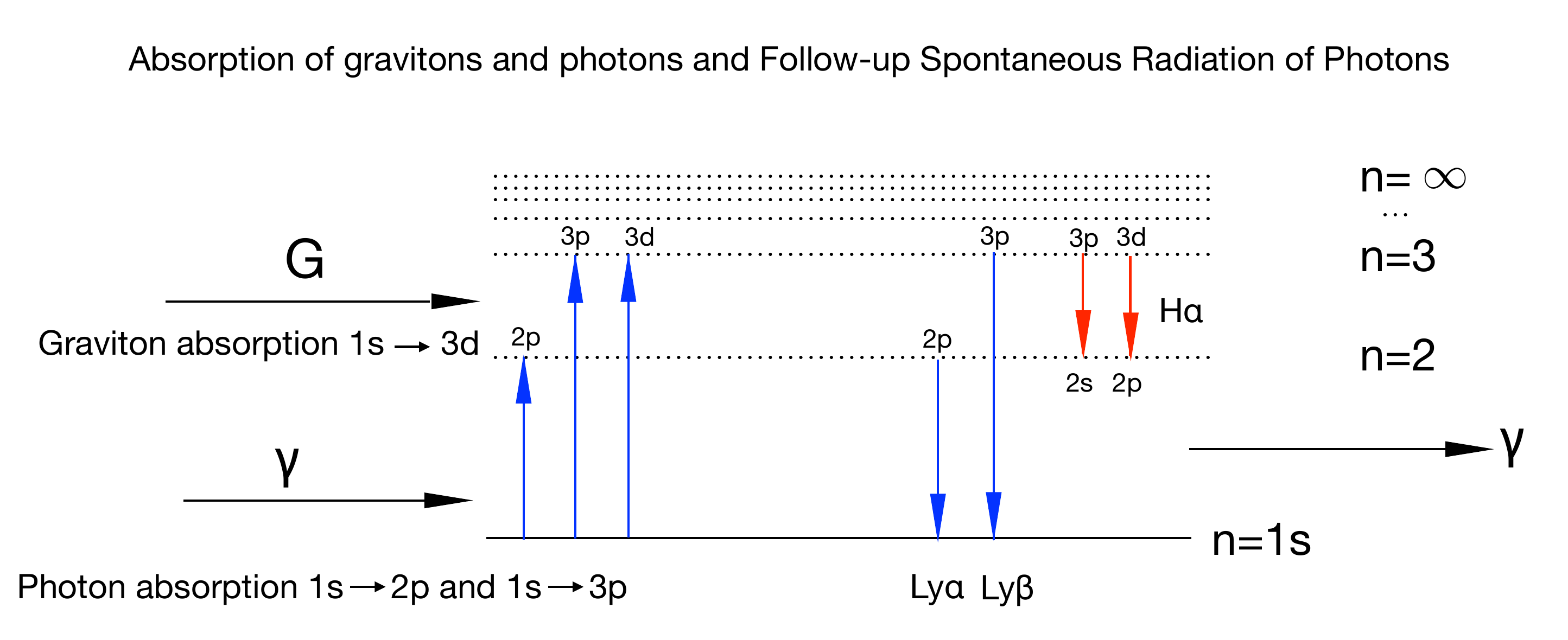} ~~
\centering
\caption{The absorption of gravitons to the $n=2$ state vanishes  (\ref{zerotrans}) due to the selection rules (\ref{selectionrules}). Therefore a spontaneous radiation from $2p$ state is mainly  from  absorption of photons, while the spontaneous radiation  from   $n=3$ state is due to the absorption of photons to the $3p$ state and due to the absorption of gravitons to the $3d$ state.  The emission of photons from the $3d$ state to the $2p$ state is induced  exclusively from absorption of gravitons.   This radiation excess would signal the additional absorption of helicity-2 particles that could be attributed to the  gravitons.}
\label{fig1} 
\end{figure}

Our proposal for detecting the traces of the background graviton radiation is based on the fundamental physical nature of photons and gravitons - their helicity, which is $h=1$ for the  photons and $h=2$  for the gravitons \cite{Savvidy:2025rqt}.   Because of this difference in their helicities   the   luminosity $L^{\gamma}_{21}$ of the Lyman-$Ly_{\alpha}$ photons from the $2p$ state is induced exclusively  by the absorption of helicity-1 photons, while  the luminosity of the Lyman-$Ly_{\beta}$ and Balmer-$H_{\alpha}$ photons from the $3p$ and $3d$  states are induced by the absorption of both quanta, the photons  and the gravitons so that the luminosities  sum up: $ L^{\gamma}_{31} + L^{\gamma}_{32} +L^g_{32} $  \cite{Savvidy2026yym}. The luminosities $L^{\gamma}_{21} $, $L^{\gamma}_{31}$  and $L^{\gamma}_{32}$ are induced by the transitions $2p \rightarrow 1s$, $3p \rightarrow 1s$ and $3p \rightarrow 2s$, while the $ L^{g}_{32} $ by 
$3d \rightarrow 2p$, see Fig.\ref{fig1}.

This difference in the origin of photons  that are radiated from the  $2p$ state and $3p$, $3d$ states is used in our definition of the ratio $\CR$, which is designed to measure the excess  of photons from the $n=3$ state compared with the $n=2$ state. This ratio can be computed and has the following form (see the next sections and the Supplemental Material):
\beqa\label{mainratio}
\CR_{obs} =  \frac{L^{\gamma}_{31} + L^{\gamma}_{32} +L^g_{32} }{L^{\gamma}_{21} } = \CR_{\gamma}  + \delta \CR_{g},
\eeqa
where
\beqa\label{photoratio}
\CR_{\gamma} = \frac{L^{\gamma}_{31} + L^{\gamma}_{32}}{L^{\gamma}_{21} } ,~~~~~~~~ \delta \CR_g =\frac{L^g_{32}}{L^{\gamma}_{21}} .
\eeqa
 The sensitivity of the graviton absorption is defined by the ratio
\beqa\label{signal1}
\frac{ \delta \CR_g }{ \CR_{\gamma} } = \frac{ L^{g}_{32} } { L^{\gamma}_{31} + L^{\gamma}_{32} } 
 \eeqa 
A possible  excess $\delta \CR_g$   would signal the additional absorption of helicity-2 particles that could be attributed to the  gravitons, the massless particles of helicity $h=2$.    The ratio  of luminosities is defined in a way  that maximally exposes the fundamental difference in the nature of photons and gravitons – their helicity, which is $h=1$ for the  photons and $h=2$  for the gravitons.  Importantly, this ratio is sensitive to any source of gravitons, and it is defined without any reference to the origin and intensity of a source.

\section{Emission and absorption of gravitons }

We obtained the following general expression  for the graviton transition  rates by a hydrogen atom (see Supplemental Material for a detailed derivation):
 \beqa\label{rate2lp2}
 Rate_g ~(n,l,m) \rightarrow (n^{'} , l-2, m^{'})= \nn\\
 \frac{6}{15} \frac{ G  m^2\omega^5_{nn^{'}}}{\hbar c^5}   \frac{l (l-1) }{(2l+1)(2l-1)} J^2_g,
 \eeqa
 where
 \be
 J_g = \int^{\infty}_{0} R_{n,l}(r) ~ R_{n^{'},l-2}(r) ~ r^4 d r,
 \ee
 and for transitions that are with the increase of the angular momentum: 
 \beqa\label{rate2lm2}
 Rate_g ~(n,l,m) \rightarrow (n^{'} , l+2, m^{'})= \nn\\ 
 \frac{6}{15} \frac{ G  m^2 \omega^5_{nn^{'} } }{\hbar c^5}   \frac{(l+1) (l+2) }{(2l+1)(2l+3)} K^2_g,
 \eeqa
 where
 \be
 K_g = \int^{\infty}_{0} R_{n,l}(r) ~ R_{n^{'},l+2}(r) ~ r^4 d r
 \ee 
and $R_{n,l}$ are hydrogen radial wave functions. The $(n,l,m)$ defines the initial state of the atom, while $(n^{'} , l \pm 2,m^{'} = m, m\pm1, m\pm2)$ defines the final states. The matrix elements vanish, unless
\beqa\label{selectionrules}
l^{'} = l \pm 2  ~~~~~~ \text{and} ~~~~~~  m^{'} =m, m\pm 1 , m \pm 2,
\eeqa
see Supplemental Material. Here we performed the summation over the final states $m^{'}$. This result reduces the calculation of the absorption and emission rates of gravitons by hydrogen atoms to the calculation of the integrals $J_g$  and $K_g $, which essentially simplifies the calculations.

These expressions are a generalisation of the photon transition rates  \cite{Dirac:1927dy,Fermi:1932xva, Fermi1954}:
 \beqa\label{photonlm1}
 Rate_{\gamma} ~(n,l,m) \rightarrow (n^{'} , l-1, any~ m^{'})= \frac{4}{3} \frac{ e^2  \omega^3_{nn^{'}}  }{\hbar c^3}   \frac{l   }{(2l+1)} J_{\gamma}^2,
 \eeqa
 where $J_{\gamma} = \int^{\infty}_{0} R_{n,l}(r) ~ R_{n^{'},l-1}(r) ~ r^3 d r$
 and 
\beqa\label{photonlp1}
 Rate_{\gamma} ~(n,l,m) \rightarrow (n^{'} , l+1, any~ m^{'})= \frac{4}{3} \frac{ e^2  \omega^3_{nn^{'}}   }{\hbar c^3}   \frac{l+1   }{(2l+1)} K_{\gamma}^2,
 \eeqa
 where $K_{\gamma} = \int^{\infty}_{0} R_{n,l}(r) ~ R_{n^{'},l+1}(r) ~ r^3 d r$. These formulas clearly demonstrate the difference in the helicities of photons and gravitons.
 
 The results (\ref{rate2lp2}) and (\ref{rate2lm2}) allow to recover the absorption and emission rates (\ref{abs13}) and (\ref{spontaneous1})   as well as obtain the transition rates to high-energy levels of the hydrogen atom, in particular, one can get
 \beqa\label{14}
 \CD_g(1s \rightarrow 4d) =  \frac{2^{24} 3^3 }{  5^{14}}   \frac{G  \pi^2}{c^2}
\eeqa
and 
 \beqa\label{spontaneous2}
\CS_g(4d \rightarrow 1s)=    \frac{2^{10} 3^5}{5^{14}}  \frac{G m^2}{  \hbar c } \Big(\frac{ e^2}{ \hbar c} \Big)^4 \Big( \frac{m e^4}{2  \hbar^3} \Big). 
\eeqa
Importantly, it follows that the absorption rate to the second energy level of the hydrogen atom vanishes:
\beqa\label{zerotrans} 
 \CD_g(1s \rightarrow 2p,2s) =0,
 \eeqa 
 due to the helicity of the gravitons.  From the above expressions  we can also obtain the ratio of graviton-to-photon transition rates:
 \beqa\label{gravtophot1}
 \frac{Rate_{g}(l \rightarrow  l-2)}{Rate_{\gamma}(l \rightarrow l-1)}= \frac{3}{10}  \frac{G m^2  \omega^2_{nn^{'}} }{e^2 c^2} \frac{l-1}{2l-1}  \frac{J^2_g}{J^2_{\gamma}} 
 \eeqa
and similarly 
\beqa\label{gravtophot2}
 \frac{Rate_{g}(l \rightarrow  l+2)}{Rate_{\gamma}(l \rightarrow l+1)}= \frac{3}{10}  \frac{G m^2  \omega^2_{nn^{'}} }{e^2 c^2} \frac{l+2}{2l+3}  \frac{K^2_g}{K^2_{\gamma}} .
 \eeqa
 In the next section we will discuss possible sources of the gravitational radiation.
 
\section{ Graviton and photon luminosities } 
 
The thermal gravitational radiation generated by the Sun (or a typical star) through the scattering of electrons and protons in a completely ionised hydrogen plasma at the core of the Sun were  estimated by  \cite{Weinberg:1964kqu, Weinberg:1964ew, Weinberg:1965nx, Weinberg:1965rz}   and  \cite{Gould, Fischer_1994, Agazie_2023, Garcia-Cely:2024ujr}. The thermal graviton frequencies form a continuum spectrum, which is a sum of radiated energies per collision  provided that there is enough time between collisions so that collisions don't interfere, that is,
\beqa\label{frequint}
 \omega_c =10^{15}~Hz <  \omega_{g} <  \omega_T = 10^{18} ~ Hz,  
\eeqa
where $\omega_c$ is the collision frequency of electrons:
\beqa
\omega_c  =  \Big(\frac{e^2}{\hbar c}\Big)^2  \Big(\frac{m_e c^2}{k T}\Big)^{3/2}  \Big(\frac{\hbar^2  n_e}{ m^2_e c}\Big),
\eeqa
and $\omega_T=kT/\hbar$ is the thermal frequency. The spectral energy density is approximately   \cite{Weinberg:1965nx}
\beqa\label{gravspecdens}
U_g  \approx  \frac{d W_g}{\omega_c  d \omega }  = \frac{64 G  m^2  }{5  c}   \Big( \frac{ k T}{  m_{e}  c^2}  \Big)^{2}   n_e    \Big( \frac{\pi}{2}  \Big)^{1/2}     \log(1/\theta_0 )^{1+\sqrt{2}}. 
\eeqa
Applying these formulas to the hydrogen plasma in the solar core of volume $V_{\odot}  \approx 2 \times 10^{31}~ cm^3$, plasma temperature $T_{\odot} \approx 10^7  K$, electron density $n_e  \approx 3 \times 10^{25} cm^{-3}$  and $\log(1/\theta_0 )  \approx 10$, one can obtain the radiation frequency interval $\triangle \omega_g$ (\ref{frequint}) ($1.88~ nm <  \lambda_{g} <  1884~nm$.
The energies  of gravitons $\varepsilon_{g}=\hbar \omega_{g}$ are in the following energy interval:
\beqa\label{kevrange}
0.66 eV <  \varepsilon_{g} < 658.26 eV .
\eeqa
The graviton  luminosity of the Sun was estimated at $L_g  \approx   8 \times 10^{14} erg/sec$  \cite{Weinberg:1972kfs,Gould}, while a recent analysis \cite{Garcia-Cely:2024ujr} shows that  
\beqa\label{sumlumin1}
L_g  \approx   1.3 \times 10^{15} erg/sec,
\eeqa
or is about $10^{24}$ gravitons per second, with the energy in the $keV$ range  (\ref{kevrange}).  This comprehensive  analysis of the gravitational emission of the Sun demonstrated that the  partial  contributions consist of:  25\% for photoproduction, 33\% for $ee$ bremsstrahlung, 24\% for $ep$ bremsstrahlung, 17\% for $eHe$ bremsstrahlung, with the rest attributed to the hydrodynamical contribution \cite{Garcia-Cely:2024ujr}. 

One should compare the gravitational and electromagnetic radiation of the Sun. The surface of the Sun  emits electromagnetic radiation across a broad spectrum, and its emission is peaked in the visible and infrared regions of the spectrum \cite{Dyson2020, 2004SoEn...76..423G}.  The spectral energy density (energy per unit volume and per unit frequency) of the Sun can be approximated  by the Planck formula of the black-body radiation with the effective temperature at about $ T_{\odot} = 5800 K$:
\beqa\label{equa5}
 U_{\gamma}(\omega,T) = \frac{\hbar \omega^3}{\pi^2  c^3}\frac{1}{e^{\frac{\hbar \omega}{k T}    }-1}.
 \eeqa
The photon luminosity of the Sun yields 
$
 L_{\gamma} = 4 \pi R^2_{_{\odot}} c  \int   U_{\gamma} d \omega,
$
where $R_{_{\odot}}$ is the radius of the Sun. This luminosity is approximately  
\beqa\label{photonlum}
 L_{\gamma}  \approx 3.83 \times 10^{33} \frac{erg}{sec}.
\eeqa
The ratio of graviton luminosity (\ref{sumlumin}) to the photon luminosity in the vicinity of the Sun surface is
\beqa\label{obserration}
\frac{L_{g}}{L_{\gamma}} \approx  10^{-18}
\eeqa
and is an extremely  small number. This ratio can be larger for  specific energy bands and space regions where the photon luminosity is smaller. In particular,  it is advantageous that the graviton absorption rate to the $n \geq 3$ states is in the Lyman ultraviolet (UV) region $91.1~nm \leq \lambda_g \leq 102.5 ~nm$, where the photon radiation spectrum in the UV region (\ref{equa5})  is less intensive  \cite{2004SoEn...76..423G}.  Stars in a galaxy may have masses within the range of about $0.1$ to about $100$ times the mass of the Sun, and the luminosities $ L_{\gamma} $ corresponding to these masses may range from about $10^{-3}$ to $10^6$ times the luminosity of the Sun \cite{Dyson2020}.

There are sources of thermal gravitons that are stronger than the Sun, namely hot white dwarfs at the beginning of their lives and hot neutron stars  \cite{Gould}. The graviton luminosities of a typical white dwarf and a typical neutron star are respectively $10^4$ and $10^{10}$  times solar luminosity  $L_g$ \cite{Gould}.  For a typical  white dwarf $L^{WD}= 10^4 L_g$ and  for a typical neutron star $L^{NS}= 10^{10} L_g$ \cite{Gould,Garcia-Cely:2024ujr},  therefore the graviton luminosity can be between $10^{19} - 10^{25} erg/sec$ and 
\beqa\label{WDNS}
\frac{L^{WD}_{g}}{L_{\gamma}} \approx  10^{-14}, ~~~~~~~\frac{L^{NS}_{g}}{L_{\gamma}} \approx 10^{-8}.
\eeqa
Their luminosities are roughly proportional to their central densities. The lifetimes during which these stars remain hot are shorter than the lifetime of the Sun, being of the order of tens of millions of years for a white dwarf and tens of thousands of years for a neutron star \cite{Gould,Dyson:2013hbl}.   

There are estimates of the magnitude and shape of the gravitational wave background that is produced by the Standard Model physics during the thermal history of the Universe from the primordial thermal plasma, the Cosmic Gravitational Microwave Background (CGMB) \cite{Ghiglieri_2015, Ringwald_2021}.    The relic gravitons can also be created from zero-point quantum fluctuations in the course of the cosmological expansion with the estimated frequencies in the range $10^{-18} - 10^{-16}$ Hz \cite{Grishchuk_1989} that would  correspond  to the transition between adjacent quantum states with $n_{max} \approx 10^{10}$.  The source of gravitational waves  in the $100$ kHz frequency range, corresponding to the transition between states adjacent  to $ n_{max} \approx   10^{4}$, induced by the annihilation of QCD axions in the clouds they may form around stellar-mass black holes were discussed in \cite{PhysRevLett.110.071105}.  

 The search for high-frequency gravitational waves in the range of kHz and GHz  were considered in \cite{Kanno_2025} and \cite{Aggarwal_2025}. The future space-based gravitational wave observatories, such as LISA and DECIGO, will cover the low-frequency band $10^{-4} - 10^{-1}$ Hz.

 Currently, the detection of the gravitational waves  by the LIGO-Virgo Collaboration is sensitive to the waves with frequencies in the range of the  $10-10^3$ Hz.   The evidence for a background stochastic gravitational  waves (SGW) signal was reported  in \cite{Agazie_2023}. The pulsar timing array (PTAs) detects the gravitational waves via the correlations they induce in the arrival time  of pulses from different pulsars, the Hellings–Downs correlations \cite{Hellings_1983ApJ}. The energy density of stochastic gravitational waves (SGW) is a small fraction of the critical energy density $\Omega_{SGW} \approx 10^{-9}$  and is in the frequency interval $ 10^{-9} - 10^{-7}$ Hz.

The above discussion of graviton emission sources and prospects of their detection shows that our observational knowledge of the background graviton radiation in different parts of the Universe is still limited, and here we will consider its value as an unknown quantity.  {\it We are interested  in investigating a possible observation of the gravitational radiation at the resonance frequencies of the hydrogen atom $ \propto 10^{15}$ Hz  (\ref{frequint}). }

\section{  Ratio of photon  luminosities   }

Because the  graviton helicity is $h=2$, the absorption rate of gravitons to the $n=2$ state vanishes (\ref{zerotrans}), while the photon absorption rate  to the $n=2$ state  (Lyman Ly$\alpha$) is non-zero.  Therefore the spontaneous radiation of photons from the $n=2$ state is induced by the absorption of photons (see Fig. \ref{fig1}).  In contrast, the spontaneous radiation of photons from $n=3$ has contributions from the absorption of both quanta: the photons  and the gravitons. This difference in the origin of photons that are spontaneously radiated from the  $n=2$ and $n=3$ states can be used to define  the excess  of photons from the $n=3$ state compared with the $n=2$ state. This excess can be attributed to the absorption of the helicity-2 particles, and in particular to gravitons. 
 
 The  ratio $\CR_{\gamma}$ is defined in the following way. The number of  hydrogen atoms that are exited to the second $2p$ and to the third  $3p$ energy  levels by absorption of photons during the time interval $\triangle t$   are   
\beqa
&&N_{2\gamma} = \CD_{\gamma}(1s \rightarrow 2p)~ N_{1s}U_{\gamma}(\omega_{21}) \triangle t, \nn\\
&&N_{3\gamma} = \CD_{\gamma}(1s \rightarrow 3p) ~N_{1s} U_{\gamma}(\omega_{31}) \triangle t, 
\eeqa
where the photon absorption and emission rates are given in (\ref{photonlm1}) and (\ref{photonlp1}). 
 The photon luminosity emitted from these energy levels can be computed in the following form:
\beqa
L^{\gamma}_{21} = \hbar \omega_{21}  N_{2\gamma} ~ \CS_{\gamma}(2p \rightarrow 1s),\nn\\
L^{\gamma}_{31} = \hbar \omega_{31}  N_{3\gamma}  ~\CS_{\gamma}(3p \rightarrow 1s),\nn\\
L^{\gamma}_{32} = \hbar \omega_{32}  N_{3\gamma}  ~\CS_{\gamma}(3p \rightarrow 2s).
\eeqa
Now the number of  hydrogen atoms excited during time interval $\triangle t$ by the absorption of gravitons to the $3d$ state is
\beqa
 N_{3g}  =  \CD_g(1s \rightarrow 3d) ~N_{1s}   U_{g}(\omega_{31}) \triangle t.
 \eeqa
The emission of photons from this $3d$ state can be only to the $2p$ state,  because $  \CS_{\gamma}(3d \rightarrow 1s)=0$, and the excess in the photon luminosity  due to the absorption of gravitons will be\footnote{Here we were not taking into account the cascade transitions. }
 \beqa
 L^g_{32}=
   \hbar \omega_{32}  ~ N_{3g}  ~\CS_{\gamma}(3d  \rightarrow 2p)  .
\eeqa
The ratio that could  play an important role in the identification  of the graviton absorption is  the ratio of the luminosities that are emitted from the second and the third energy levels\footnote{The luminosities of the Lyman lines are $L^{ \gamma}_{21} $  and   $L^{ \gamma}_{31}   $, while   the Balmer line luminosity is $L^{\gamma}_{32}$.}:
\beqa\label{basrat} 
\CR_{\gamma} &=& \frac{L^{\gamma}_{31} + L^{\gamma}_{32}}{L^{\gamma}_{21} } =  \xi \eta  \frac{ U_{\gamma}(\omega_{31})  }{  U_{\gamma}(\omega_{21}) },
\eeqa
where $\xi$ and $\eta$ are rational numbers given in the Supplemental Material. The ratio that includes the contribution of the graviton absorption is
\beqa\label{totalgra}
\CR_{obs} =  \frac{L^{\gamma}_{31} + L^{\gamma}_{32} +L^g_{32} }{L^{\gamma}_{21} }=  \CR_{\gamma} +\delta \CR_g, 
\eeqa
where the strength of the gravitational signal can be defined as  
\beqa
  \delta \CR_g =\frac{L^g_{32}}{L^{\gamma}_{21}}.
\eeqa
The sensitivity (signal-to-noise ratio) of the graviton absorption can be defined as the ratio
\beqa\label{signal}
\frac{\delta \CR_g }{ \CR_{\gamma} } = \zeta \frac{4}{9} \frac{G m^2}{\hbar c } \Big(\frac{e^2}{\hbar c} \Big)~ \frac { U_{g}(\omega_{31})  }{ U_{\gamma}(\omega_{31}) },
\eeqa 
where $\zeta$  is a rational number provided in the Supplemental Material. 
Using the relations (\ref{basrat}) - (\ref{signal})     the gravitational energy density  can be expressed in following form:
\beqa\label{observable}
 U_{g}(\omega_{31})   = U_{\gamma}(\omega_{31}) \Big(\frac{\CR_{obs}}{ \CR_{\gamma}}  -1\Big) ~J,
\eeqa
where  
$$
J  = \frac{1}{\zeta \frac{4  }{9} \frac{G m^2}{\hbar c } \Big(\frac{e^2}{\hbar c}  \Big) }   \approx 1.76121  \times 10^{47}.
$$  
To estimate the gravitational energy density $U_{g}(\omega) $  one should know precisely the photon energy density $ U_{\gamma}(\omega )$, defining the ratio $\CR_{\gamma}$  in (\ref{basrat}), and to measure the ratio $\CR_{obs}$   (\ref{totalgra}).

In order to measure the signal noise,  that is, the photon energy density $ U_{\gamma}(\omega )$ and the  ratio $\CR_{\gamma}$,   as precisely  as possible one can extend the above consideration to the high-energy levels. The absorption of photons by hydrogen atoms in the $1s$ state will excite the  $np$ states, while the absorption of gravitons will excite the  $nd$ states.  Therefore the Lyman emission lines $np  \rightarrow 1s$ have a pure electromagnetic origin, because there are no $nd  \rightarrow 1s$ photon emissions. Thus the photon background energy densities $U_{\gamma}(\omega_{n1})$ can be measured through the ratios (see  the Supplemental Material):
\beqa\label{lymanrati}
 \frac{Ly_{\beta}}{Ly_{\alpha}}  = \frac{3^{20}}{2^{36}} \frac{U_{\gamma}(\omega_{31})}{  U_{\gamma}(\omega_{21})},~~~~ 
 \frac{Ly_{\gamma}}{Ly_{\alpha}} = \frac{2^{5} 3^{24}}{5^{22}} \frac{U_{\gamma}(\omega_{41})}{  U_{\gamma}(\omega_{21})}. 
\eeqa
 Alternatively, the Balmer emission lines  $np  \rightarrow 2s$ and $nd  \rightarrow 2p$ have a contribution from the absorption of photons and gravitons:
\beqa\label{enerratio4}
\frac{H_{\beta}}{H_{\alpha}}  
 =   \frac{3}{5} \frac{G m^2}{\hbar c } \Big(\frac{e^2}{\hbar c} \Big)~ \frac { U_{g}(\omega_{41})  }{ U_{\gamma}(\omega_{41}) },~~\frac{H_{\gamma}}{H_{\alpha}} = 
 \frac{84}{125} \frac{G m^2}{\hbar c } \Big(\frac{e^2}{\hbar c} \Big)~ \frac { U_{g}(\omega_{51})  }{ U_{\gamma}(\omega_{51}) },
\eeqa
and  depend on  gravitational energy densitiy  $U_{g}(\omega)$ thus allowing to increase the required precision by combining  the measurements of $Ly\alpha$,  $Ly\beta$, $Ly\gamma$,  and $H\alpha$,  $H\beta$, $H\gamma$ transitions.
 
\section{  Spectroscopical observation}

  An important question is how the expressions  (\ref{signal}) -(\ref{enerratio4}) can be used to provide meaningful constraints on the gravitational radiation from stars in our and nearby galaxies, as well as on the radiation from distant galaxies, quasi-stellar objects  (QSO), and gamma-ray bursts.  The thermal gravitational radiation of stars  can be estimated theoretically by using   (\ref{obserration}) and (\ref{WDNS}):
\beqa
\frac{\delta \CR_g}{\CR_{\gamma} } \approx  10^{-18} ~ \text{-}  ~ 10^{-8}.
\eeqa
This signal-to-noise ratio is extremely  small\footnote{For the Lyman series this ratio is larger by two-three orders of magnitude and can be deduced from the spectral graph presented in \cite{Garcia-Cely:2024ujr}.}.  Another  difficulty in {\it estimating the Sun's gravitational radiation}  lies in the fact that  the temperature  of the Sun's atmosphere changes across its distinct physical layers and that the layers have different temperature profiles  \cite{Behring_1976ApJ, Delbouille, 1996ApOpt..35.2747A,  Asplund_2009,SOHO_SUMER}. 

The UV luminosity of the Lyman radiation lines  $Ly_{\alpha}$ and $Ly_{\beta}$ are induced in the Sun's chromosphere and transient layers at high temperature $, T_{\odot ~ chom} \approx  10^4 - 10^6 K$:
\beqa
Ly{\alpha}    \approx 2 \times 10^{28}  erg/sec,~~~Ly{\beta}   \approx 3 \times 10^{26}  erg/sec,
\eeqa
while the Balmer absorption line  $H_{\alpha}$ appears due to the scattering of photons on a neutral part of the hydrogen plasma of the Sun's photosphere at a lower temperature  $T_{\odot ~photo} \approx 5800 K$:
\beqa
H{\alpha} \approx 1.7 \times 10^{30}  erg/sec, ~~~H{\beta}  \approx 1.8 \times 10^{30}  erg/sec. 
\eeqa
These Lyman and Balmer spectral lines are induced in different layers of the Sun's atmosphere at different temperatures and can't be used for our estimates.  In order to measure and to obtain direct observational constraints on the gravitational radiation  through the ratio $ \delta \CR_g / \CR_{\gamma} $ one would need to clearly identify and measure the radiation incoming  from the identical regions of the Sun's atmosphere.  This requirement has a general character and is valid for spectroscopic measurements  of all possible sources of the gravitational radiation. 
  
 Recent JWST spectroscopic observations  allow  to study the most distant galaxies at $z \approx 11-13$ and  the properties of the neutral, pristine HI gas that is surrounding  the first galaxies. The presence of a copious amount of pristine HI gas was discovered by measuring  the  strong Ly$\alpha$ emission and  absorption lines in a large spectroscopic sample of star-forming galaxies at $z = 5.5 - 13.4$ observed with the JWST infrared telescope \cite{Bunker2023,  2025A&A...693A..60H,  Kashino_2023,heintz2023,  2024ApJ...962...24S,ning2026}. 
 
A typical spectrum of a quasar shows a quasar continuum and emission lines, and the absorption lines produced by galaxies and the intergalactic material that lies between the quasar and the observer. The hydrogen gas, in galaxies or between galaxies, that happens to lie between the (quasi-stellar object) QSO and observer, leaves its signature on the spectrum of the QSO in the form of absorption lines.  Any neutral hydrogen gas uniformly distributed in the intergalactic medium (IGM) produces a smooth, continuous absorption lines in the spectra of distant sources, such as  QSOs.

The number density $n_{HI}$ and the column density  $\CN_{HI}$ of the intergalactic hydrogen clouds were measured by  the Gunn-Peterson (GP) {\it optical depth} $\tau_{GP}$  and by the {\it equivalent width}  $W_{\lambda}$ of the absorption lines \cite{GunnPeterson1965, Becker2001,Fan2006, 2025A&A...693A..60H}.  In the expanding Universe the propagation of the electromagnetic radiation through the intergalactic hydrogen gas  is described by the GP formula that depends on the redshift $z$ and has the following form  \cite{GunnPeterson1965}:
 \beqa\label{GPoptdep}
 \tau^{\gamma}_{GP}= \frac{\pi e^2}{m c} f  \lambda ~ \frac{n_{HI}}{H(z)},
 \eeqa
 where $\lambda $ is the rest-frame wavelength of the transitions,  $H(z)$ is the Hubble parameter, and $n_{HI}$ is a neutral fraction of the hydrogen gas.   The GP trough detected in  the spectrum of SQO's  shows complete absorption in the $Ly\alpha$,  $Ly\beta$, and $Ly\gamma$ transitions.
 
 In order to evaluate the propagation and the absorption of the gravitational radiation that is passing through the hydrogen gas one should introduce the concept of  '{\it gravitational depth}'.    Using the gravitational cross-sections provided  in the Supplemental  Material  one can derive the  extension of the Gunn-Peterson formula  for  the  intensity of the {\it gravitational signal} from $Ly\beta$, $Ly\gamma$, and higher lines:
 \beqa\label{gravitdepth}
  \tau^{g}_{GS}= \frac{\pi Gm}{2 c}  \Big(\frac{e^2}{\hbar c}\Big)^2   g  \lambda  ~\frac{n_{HI}}{H(z)},
 \eeqa 
where $g$ is the 'gravitational oscillator strength' (see the Supplemental Material for details). One can estimate the strength of the gravitational signal by calculating  the ratio of the gravitational to optical depths at a given wavelength:
\beqa\label{depthratio}
\frac{  \tau^{g}_{GS}  }{  \tau^{\gamma}_{GP} } = \frac{ Gm^2}{ 2\hbar c}  \Big(\frac{e^2}{\hbar c}\Big) \frac{g }{f }.
\eeqa
The ratio of Gunn-Peterson optical depths within the Lyman series can be obtained  by using the expression (\ref{GPoptdep}). For the same neutral hydrogen density they are:
\beqa\label{factors}
&& \frac{ \tau_{GP}(Ly \alpha) }{ \tau_{GP}(Ly \beta) }=    \frac{ f_{21} \lambda_{21} }{f_{31}\lambda_{31} } \approx  6.2591, \nn\\
&& \frac{ \tau_{GP}(Ly \alpha) }{ \tau_{GP}(Ly \gamma) }=    \frac{ f_{21} \lambda_{21} }{f_{41}\lambda_{41} } \approx  16.9451.
 \eeqa
Their importance  for our consideration consists in the fact that  the $Ly\beta$ and $Ly\gamma$ transitions are getting a contribution from the absorption of gravitons (\ref{gravitdepth}) interfering with the absorption of photons.  Any deviation from the factors above (\ref{factors}) may signal a possible contribution of gravitons.    The spectroscopical measurement  of optical depths between $Ly\alpha$ and   $Ly\beta$, $Ly\gamma$  transitions appears to be  smaller than the factors above\footnote{The optical depths provided in \cite{Fan2006} are $ \tau_{GM}(Ly \alpha)= (0.85 \pm 0,05) (\frac{1+z}{5})^{4.3 \pm 0.3}, 
\tau_{GM}(Ly \beta)= (0.38 \pm 0,05) (\frac{1+z}{5})^{4.3 \pm 0.3}$.} \cite{Fan2006}:
\beqa\label{factors1}
&& \frac{ \tau_{GP}(Ly \alpha) }{ \tau_{GP}(Ly \beta) }   \approx   2.5 -2.9 , \nn\\
&& \frac{ \tau_{GP}(Ly \alpha) }{ \tau_{GP}(Ly \gamma) }  \approx  4.4 - 5.7,
 \eeqa
 indicating that $Ly\beta$ and $Ly\gamma$ are more sensitive to a large neutral fraction than $Ly\alpha$.    This deviation is too large to be interpreted as a contribution of the intergalactic  gravitational radiation if one compares it with the ratio (\ref{depthratio}).  It just tells that a detailed     investigation of the optical and gravitational depths can provide a possible path to detect the intergalactic  gravitational radiation.

 \section{Conclusions}

We derive general expressions for the absorption and emission of gravitons by hydrogen atoms (\ref{rate2lp2}) and (\ref{rate2lm2}).  The absorption rate of gravitons by hydrogen atoms  is proportional to the number of  atoms   and to the graviton energy density (\ref{absorategrav}).   We define the ratios of photon spectral luminosities $\CR_{\gamma}$  and $\CR_{obs}$  in (\ref{mainratio}), (\ref{photoratio}) and (\ref{signal1}), which are sensitive to the absorption of  gravitons by hydrogen atoms scattered in the interstellar and intergalactic media. The expression (\ref{observable}) defines the gravitational radiation through the ratios $\CR_{\gamma}$  and $\CR_{obs}$ and may provide a useful tool to estimate its values.    The ratio $\CR_{\gamma}$ is sensitive to any source of gravitons and provides a possible method for  estimating  its intensity. The spectroscopic measurements of the ratios may help to put the upper bound on the gravitational energy density in different regions of the space and in a particular epoch of the cosmic history.   

 We extended the Gunn-Peterson optical depth  formula (\ref{GPoptdep}) to the propagation of the gravitational radiation through the  intergalactic hydrogen gas (\ref{gravitdepth}) and estimated  their relative values (\ref{depthratio}). Their importance consists in the fact that  the $Ly\beta$ and $Ly\gamma$ transitions are getting a contribution from the absorption of gravitons (\ref{gravitdepth}) and interfere with the absorption of photons.  Any deviation from the electromagnetic factors may signal a possible contribution of gravitons.

This investigation should be extended in various directions, by inclusion of high-order QED corrections, by taking into account the multi-photon cascade transitions in hydrogen atoms and possible stimulated transitions,  quadrupole photon transitions with the aim to increase the precision  of the $\CR_{\gamma}$ value. The detailed analysis  of spectral densities of potential  gravitational sources will be important and is a part of future investigation. 
\section*{Acknowledgements}

I would like to thank Pavlos Savvidis and  Pengming Zhang for stimulating discussions  and kind hospitality at the Westlake University and the Sun Yat-Sen University, where part of this work was conducted. 

\section*{Data Availability}

All data are incorporated into the article and its online Supplemental Material.

\section{Supplemental Material}

\subsection{Explicit expression for  the ratios $\CR_{\gamma}$ and $\CR_{obs}$}

The spontaneous radiation of photons  from  the $n \geq 3$ states has a contribution from absorption of background photons and gravitons. The spontaneous radiation of gravitons from the $n \geq 3$ states   is a much slower process and can be ignored compared with the photon radiation, which is given by the expression  (\ref{balmprobmat}),  (\ref{balmprob1mat}).   The spontaneous transition rates for the photons are
 \beqa\label{balmprobmat}
&&\CS_{\gamma}(2p \rightarrow 1s) = \frac{2^9}{3^8} \Big(\frac{e^2}{\hbar c}\Big)^3   \Big(\frac{m e^4}{2  \hbar^3}\Big) ,\nn\\
&& \CS_{\gamma}(3p \rightarrow 1s) = \frac{1}{2^4  3}  \Big(\frac{e^2}{\hbar c}\Big)^3   \Big(\frac{m e^4}{2  \hbar^3}\Big) , \nn\\
&&\CS_{\gamma}(3d \rightarrow 2p) = \frac{3\  2^{17}}{ 5^{11}} \Big(\frac{e^2}{\hbar c}\Big)^3   \Big(\frac{m e^4}{2  \hbar^3}\Big),\nn\\
&&\CS_{\gamma}(3p \rightarrow 2s) = {\bf \frac{2^{14} }{3\ 5^{9} } }\Big(\frac{e^2}{\hbar c}\Big)^3   \Big(\frac{m e^4}{2  \hbar^3}\Big),~\nn\\
&&\CS_{\gamma}(3s \rightarrow 2p) = \frac{2^9 3 }{5^9} \Big(\frac{e^2}{\hbar c}\Big)^3   \Big(\frac{m e^4}{2  \hbar^3}\Big), ~\nn\\
&&\CS_{\gamma}(4p \rightarrow 2s) = \frac{2^{7} 5}{  3^{12}} \Big(\frac{e^2}{\hbar c}\Big)^3   \Big(\frac{m e^4}{2  \hbar^3}\Big),~\nn\\
&&\CS_{\gamma}(4d \rightarrow 2p) = \frac{2^{12}  }{  3^{13}} \Big(\frac{e^2}{\hbar c}\Big)^3   \Big(\frac{m e^4}{2  \hbar^3}\Big),.... 
 \eeqa
and have the following magnitudes:   
 \beqa\label{balmprob1mat}
 && (2p \rightarrow 1s) =6.27 \times 10^{8} \frac{1}{sec},\nn\\
&& (3p \rightarrow 1s) =1.67 \times 10^{8} \frac{1}{sec},\nn\\
 &&(3d \rightarrow  2p) =6.47 \times 10^{7} \frac{1}{sec},\nn\\
&& (3p \rightarrow 2s) =2.25 \times 10^{7} \frac{1}{sec},~  \nn\\
&&(3s \rightarrow 2p) =6.32 \times 10^{6} \frac{1}{sec},~\nn\\
&& (4p \rightarrow 2s) =   9.67 \times 10^{6} \frac{1}{sec},~  \nn\\
&& (4d \rightarrow 2p) =   2.06 \times 10^{7} \frac{1}{sec},~ .....~~~~
\eeqa  
The absorption rate of the photons has the following form:
\beqa\label{photonabsormat}
&& \CD_{\gamma}(1s \rightarrow 2p) = \frac{ 2^{17}}{3^{10}} \Big(\frac{e^2}{\hbar c}\Big)^{-1}   \Big(\frac{ \pi^2 \hbar }{ m^2 c}\Big) ,\nn\\
&&\CD_{\gamma}(1s \rightarrow 3p) = \frac{3^6}{2^{11}}  \Big(\frac{e^2}{\hbar c}\Big)^{-1}   \Big(\frac{ \pi^2 \hbar }{ m^2 c}\Big), \nn\\
&&\CD_{\gamma}(1s \rightarrow 4p) = \frac{2^{24} 3^2 }{5^{13}}  \Big(\frac{e^2}{\hbar c}\Big)^{-1}   \Big(\frac{ \pi^2 \hbar }{ m^2 c}\Big), \nn\\
&&\CD_{\gamma}(1s \rightarrow 4d) = \frac{  }{ }  \Big(\frac{e^2}{\hbar c}\Big)^{-1}   \Big(\frac{ \pi^2 \hbar }{ m^2 c}\Big), \nn\\
&& \CD_{\gamma}(2p  \rightarrow 3d) = \frac{3^6 2^{25}}{5^{13}}  \Big(\frac{e^2}{\hbar c}\Big)^{-1}   \Big(\frac{ \pi^2 \hbar }{ m^2 c}\Big),\nn\\
&& \CD_{\gamma}(2s \rightarrow 3p ) = \frac{3^6 2^{22}}{5^{12}}  \Big(\frac{e^2}{\hbar c}\Big)^{-1}   \Big(\frac{ \pi^2 \hbar }{ m^2 c}\Big) ,~\nn\\
&& \CD_{\gamma}(2p  \rightarrow 3s) = \frac{3^6 2^{17}}{5^{12}}  \Big(\frac{e^2}{\hbar c}\Big)^{-1}   \Big(\frac{ \pi^2 \hbar }{ m^2 c}\Big), ......
 \eeqa
with the following numerical values:
 \beqa
&& \CD_{\gamma}(1s \rightarrow 2p)  \approx 1.27 \times 10^{20} \frac{cm}{gram},\nn\\
&&\CD_{\gamma}(1s \rightarrow 3p)  \approx 2.04 \times 10^{19} \frac{cm}{gram}, \nn\\
&& \CD_{\gamma}(2p \rightarrow 3d)  \approx 1.15 \times 10^{21} \frac{cm}{gram},\nn\\
&&\CD_{\gamma}(2s \rightarrow 3p)  \approx 7.18 \times 10^{20} \frac{cm}{gram},  \nn\\
&&\CD_{\gamma}(2p \rightarrow 3s)  \approx 2.24 \times 10^{19} \frac{cm}{gram},....
 \eeqa
 The dimensionless oscillator strength is defined as  
 \beqa
 f_{mn}= \frac{2m \omega_{nm}}{3 \hbar} \vert \langle m \vert  x_i \vert n  \rangle \vert^2
 \eeqa
 and has the following numerical values:
 \beqa
&& f_{21}  = \frac{2^{13}}{3^9},~~ f_{31} = \frac{3^4}{2^{10}}, ~~f_{41} = \frac{2^{18} 3^3}{5^{12}},\nn\\
&&f_{32} = \frac{2^{18} 3^4}{5^{11}},~~ f_{42} = \frac{2^{15} 5}{3^{13}},~~ f_{52} = \frac{2^{18} 3^5 5^5}{7^{15}},....
 \eeqa
Using the  photon spontaneous transition rates (\ref{balmprobmat})  one can obtain the emission ratio $\CR_{\gamma}$.  The  ratio $\CR_{\gamma}$ is defined in the following way. The number of  hydrogen atoms that are exited to the second $n=2$ and to the third  $n=3$ energy  levels by absorption of photons during the time interval $\triangle t$   are   
\beqa
&&N_{2\gamma} = \CD_{\gamma}(1s \rightarrow 2p)~ N_{1s} ~U_{\gamma}(\omega_{21}) \triangle t, \\
&&N_{3\gamma} = \CD_{\gamma}(1s \rightarrow 3p)~ N_{1s} ~U_{\gamma}(\omega_{31}) \triangle t, \nn\\
&&N_{4\gamma} = \CD_{\gamma}(1s \rightarrow 4p)~ N_{1s} ~U_{\gamma}(\omega_{41}) \triangle t, 
\eeqa
where the photon absorption and emission rates are given above. 
 The photon luminosity emitted from these energy levels can be computed in the following form:
\beqa
L^{\gamma}_{21} = \hbar \omega_{21} ~  N_{2\gamma} ~ \CS_{\gamma}(2p \rightarrow 1s),\nn\\
L^{\gamma}_{31} = \hbar \omega_{31} ~ N_{3\gamma}  ~\CS_{\gamma}(3p \rightarrow 1s),\nn\\
L^{\gamma}_{32} = \hbar \omega_{32} ~ N_{3\gamma}  ~\CS_{\gamma}(3p \rightarrow 2s).
\eeqa
The number of  hydrogen atoms excited during the time interval $\triangle t$ by the absorption of gravitons is
\beqa
 N_{3g}  = N_{1s}    ~ \CD_g(1s \rightarrow 3d) ~U_{g}(\omega_{31}) \triangle t,
 \eeqa
 and the excess in the photon luminosity  due to the absorption of gravitons will be\footnote{Here we were not taking into account the cascade transitions. }
 \beqa
 L^g_{32}=
  N_{3g}   \hbar \omega_{32}  ~\CS_{\gamma}(3d  \rightarrow 2p)  .
\eeqa
The ratio that could  play an important role in the identification  of the graviton absorption is  the ratio of the luminosities that are emitted from the second and the third energy levels\footnote{The luminosities of the Lyman lines are $L^{ \gamma}_{21} $  and   $L^{ \gamma}_{31}   $, while   the Balmer line luminosity is $L^{\gamma}_{32}$.}:
\beqa\label{basrat} 
\CR_{\gamma} &=& \frac{L^{\gamma}_{31} + L^{\gamma}_{32}}{L^{\gamma}_{21} } \nn\\
&=&\frac{ N_{3\gamma} }{ N_{2\gamma} }  \times \frac{\omega_{31}  ~\CS_{\gamma}(3p \rightarrow 1s) + \omega_{32}    ~\CS_{\gamma}(3p \rightarrow 2s)}{\omega_{21}    ~ \CS_{\gamma}(2p \rightarrow 1s)},
\eeqa
where the photons emission ratio 
\beqa\label{threelevelcasemat}
\xi= \frac{ \omega_{31} \CS_{\gamma}(3p \rightarrow 1s)  + \omega_{32} \CS_{\gamma}(3p \rightarrow 2s) }{\omega_{21} \CS_{\gamma}(2p \rightarrow 1s) }   =\frac{32304177  }{100 000 000} 
\eeqa
is a pure rational number and 
\be\label{absbasrat}
\frac{N_{3\gamma}}{ N_{2\gamma} } = \frac{\CD_{\gamma}(1s \rightarrow 3p) ~U_{\gamma}(\omega_{31} )  }{\CD_{\gamma}(1s \rightarrow 2p)~ U_{\gamma}(\omega_{21}  )}  = \frac{3^{16}}{2^{28}} \frac{ U_{\gamma}(\omega_{31})  }{  U_{\gamma}(\omega_{21}) } =\eta \frac{ U_{\gamma}(\omega_{31})  }{  U_{\gamma}(\omega_{21}) }. 
\ee
Thus
\beqa\label{basrat1} 
\CR_{\gamma}  &=&\xi \eta  \frac{ U_{\gamma}(\omega_{31})  }{  U_{\gamma}(\omega_{21}) }.
\eeqa
The contribution of photons and gravitons to the ratio is
\beqa\label{totalgra}
\CR_{obs} =  \frac{L^{\gamma}_{31} + L^{\gamma}_{32} +L^g_{32} }{L^{\gamma}_{21} }, ~~~~~~~~~~  \CR_{obs} = \CR_{\gamma} + \delta \CR_g,
\eeqa
and would signal  the additional absorption to the $3d$ state by massless particles of helicity $h=2$:
\beqa\label{gracon} 
\delta \CR_g =\frac{L^g_{32}}{L^{\gamma}_{21}}    =\frac{N_{3g}     }{N_{2\gamma}   } \times  \frac{  \omega_{32}~ \CS_{\gamma}(3d  \rightarrow 2p)     }{ \omega_{21} ~ \CS_{\gamma}(2p  \rightarrow 1s) }.
\eeqa
The sensitivity of the graviton absorption can be defined as the ratio
\beqa\label{signal}
  \frac{\delta \CR_g }{ \CR_{\gamma} } =  
 \frac{N_{3g} }{N_{3\gamma} } \times \frac{  \omega_{32}~ \CS_{\gamma}(3d  \rightarrow 2p)     }{\omega_{31}  ~\CS_{\gamma}(3p \rightarrow 1s) + \omega_{32}    ~\CS_{\gamma}(3p \rightarrow 2s)},
\eeqa 
where
\beqa\label{threelevelg}
\zeta= \frac{ \omega_{32}~ \CS_{\gamma}(3d \rightarrow 2p) }{ \omega_{31} ~\CS_{\gamma}(3p \rightarrow 1s)  + \omega_{32}~ \CS_{\gamma}(3p \rightarrow 2s) }   =\frac{65536 }{1107825}.
\eeqa
The amplitude of the gravitational signal (\ref{signal}) is   proportional to the ratio of atoms excited by gravitons and photons:
\be\label{unicond}
 \frac{N_{3g} }{N_{3\gamma} } = \frac{N^{g}_{1s}    ~ \CD_g(1s \rightarrow 3d) ~U_{g}(\omega_{31}) \triangle t_g}{N^{\gamma}_{1s} ~\CD_{\gamma}(1s \rightarrow 3p) ~U_{\gamma}(\omega_{31}) \triangle t_{\gamma}}.
\ee
When a hydrogen gas is uniformly irradiated by a flux of photons and gravitons, then $N^{g}_{1s} = N^{\gamma}_{1s}  $, $ \triangle t_g = \triangle  t_{\gamma}$, and the ratio reduces to 
\be\label{enerratio3}  
 \frac{N_{3g} }{N_{3\gamma} } = \frac { \CD_g(1s \rightarrow 3d) ~U_{g}(\omega_{31})  }{ \CD_{\gamma}(1s \rightarrow 3p)~ U_{\gamma}(\omega_{31}) } = \frac{4}{9} \frac{G m^2}{\hbar c } \Big(\frac{e^2}{\hbar c} \Big)~ \frac { U_{g}(\omega_{31})  }{ U_{\gamma}(\omega_{31}) }.
\ee
By using the relations  (\ref{signal}) and (\ref{totalgra}) and the expressions  (\ref{basrat}) and  (\ref{gracon})    the gravitational energy density in (\ref{enerratio3}) can be expressed in following form:
\beqa\label{observable}
 U_{g}(\omega_{31})   = U_{\gamma}(\omega_{31}) \Big(\frac{\CR_{obs}}{ \CR_{\gamma}}  -1\Big) ~J,
\eeqa
where  
$$
J  = \frac{1}{\zeta \frac{4  }{9} \frac{G m^2}{\hbar c } \Big(\frac{e^2}{\hbar c}  \Big) }   \approx 1.76121  \times 10^{47}.
$$  
To estimate the gravitational energy density $U_{g}(\omega_{31}) $ one should  calculate the ratio $\CR_{\gamma}$  in  (\ref{basrat1}) and to measure  $\CR_{obs}$  in  (\ref{totalgra}):
\beqa
\CR_{obs} = \frac{Ly_{\beta} + H_{\alpha}}{Ly_{\alpha} }.
\eeqa
In order to calculate the photon energy densities  and the ratio $\CR_{\gamma}$ as precisely  as possible it is important to extend the above consideration to the high-energy levels. The absorption of photons by hydrogen atoms in the $1s$ state will excite the  $np$ states, while the absorption of gravitons   will excite the  $nd$ states.  Therefore the Lyman $np  \rightarrow 1s$ emission lines $Ly_{\alpha}$,  $Ly_{\beta}$, $Ly_{\gamma}$ ...   have a pure electromagnetic origin, because there is no $nd  \rightarrow 1s$ photon emission from  $nd$ states. This would provide a more accurate, free from graviton contribution, calculation of  the photon background energy densities  through the ratios
\beqa
&&\frac{Ly_{\beta}}{Ly_{\alpha}}\equiv\frac{L^{\gamma}_{31}(3p  \rightarrow1s) }{L^{\gamma}_{21}(2p  \rightarrow1s)}= \frac{3^{20}}{2^{36}} \frac{U_{\gamma}(\omega_{31})}{  U_{\gamma}(\omega_{21})},\nn\\
&&\frac{Ly_{\gamma}}{Ly_{\alpha}}\equiv\frac{L^{\gamma}_{41}(4p  \rightarrow1s) }{L^{\gamma}_{21}(2p  \rightarrow1s)}= \frac{2^{5} 3^{24}}{5^{22}} \frac{U_{\gamma}(\omega_{41})}{  U_{\gamma}(\omega_{21})}. 
\eeqa
 In contrast, the Balmer $np  \rightarrow 2s$ and $nd  \rightarrow 2p$   emission lines $H_{\alpha}$,  $H_{\beta}$,  $H_{\gamma}$ ...  have contribution from absorption of photons and gravitons:
\beqa
&&\frac{H_{\beta}}{H_{\alpha}} \equiv  \frac{  L^{\gamma}_{42} +L^g_{42} }{ L^{\gamma}_{32} +L^g_{32}  }  =\frac{N_{4\gamma} \omega_{42} }{ N_{3\gamma} \omega_{32}}  \times   \nn\\
&&  \frac{  \CS_{\gamma} (4p \rightarrow 2s )  + (N_{4g}/ N_{4\gamma})~  \CS_{\gamma}  (4d \rightarrow 2p)  }{   \CS_{\gamma} (3p \rightarrow 2s)  + (N_{3g}/N_{3\gamma}) ~\CS_{\gamma}  (3d \rightarrow 2p) },
\eeqa
where
\be\label{enerratio4}
 \frac{N_{4g} }{N_{4\gamma} } = \frac { \CD_g(1s \rightarrow 4d) ~U_{g}(\omega_{41})  }{ \CD_{\gamma}(1s \rightarrow 4p)~ U_{\gamma}(\omega_{41}) } = 
 \frac{3}{5} \frac{G m^2}{\hbar c } \Big(\frac{e^2}{\hbar c} \Big)~ \frac { U_{g}(\omega_{41})  }{ U_{\gamma}(\omega_{41}) },
\ee
and the ratio $ N_{3g}/N_{3\gamma} $ is given in (\ref{enerratio3}). This would define the density $ U_{g}(\omega_{41})$. Similarly,
\beqa
&&\frac{H_{\gamma}}{H_{\alpha}} \equiv \frac{  L^{\gamma}_{52} +L^g_{52} }{ L^{\gamma}_{32} +L^g_{32}  }=\    \frac{N_{5\gamma} ~\omega_{52} }{ N_{3\gamma}~ \omega_{32}}  \times \nn\\
&& 
\frac{  \CS_{\gamma} (5p \rightarrow 2s )  + (N_{5g}/ N_{5\gamma}) ~ \CS_{\gamma}  (5d \rightarrow 2p)  }{   \CS_{\gamma} (3p \rightarrow 2s)  + (N_{3g}/N_{3\gamma}) ~\CS_{\gamma}  (3d \rightarrow 2p) },
\eeqa
where
\be\label{enerratio4}
 \frac{N_{5g} }{N_{5\gamma} } = \frac { \CD_g(1s \rightarrow 5d) ~U_{g}(\omega_{51})  }{ \CD_{\gamma}(1s \rightarrow 5p)~ U_{\gamma}(\omega_{51}) } = 
 \frac{84}{125} \frac{G m^2}{\hbar c } \Big(\frac{e^2}{\hbar c} \Big)~ \frac { U_{g}(\omega_{51})  }{ U_{\gamma}(\omega_{51}) }. 
\ee

\subsection{Graviton transition rates and selection rules}

 The quantum-mechanical  quadrupole  transition rate $\CS_g$ of an electron from  the state  $m$ to the state $n$ with the radiation of graviton is
 \be\label{QMEinstein}
(Transition~ Rate~  m \rightarrow n)_g =  \frac{1}{\hbar \omega_{mn}}\bar{\frac{d \CE}{d t}} = \frac{G}{45 c^5 \hbar \omega_{mn} } ~ \vert \langle n \vert \dddot{D}_{ij} \vert m \rangle  \vert^2 ,
\ee
 and taking into account the time dependence of the wave functions $e^{i \omega_{mn} t}$ for $\CS_g$
 we will get\footnote{A field-theoretical derivation of the formula (\ref{QMEinstein2}) can be found in    \cite{Weinberg:1972kfs} on page 286, formula (10.8.6) and in \cite{Gould}. The quantum-mechanical effects, such as fine structure, the Lamb shift, and hyperfine structure were not considered.}
 \be\label{QMEinstein2}
\CS_g(m \rightarrow n) =  \frac{2 G \omega^5_{mn}}{45 \hbar c^5} ~ \vert \langle n \vert  D_{ij} \vert m \rangle  \vert^2,~~~~~~~~~ \hbar \omega_{mn} = E^{(m)} - E^{(n)}, 
\ee
where the quadrupole momentum tensor  is
\beqa
D_{ij}= \int \rho (3 x_i x_j -\delta_{ij} \vec{x}^2) d V
\eeqa
and $\rho$ is the density of mass.     In order to calculate the matrix elements of the quadrupole momentum in (\ref{QMEinstein2}) we derive the spherical harmonics identities:
\beqa
&\sqrt{\frac{8 \pi}{3}} Y_{11} ~ \sqrt{\frac{8 \pi}{3}} Y_{11} ~  Y_{l, m} = \nn\\
&\sqrt{\frac{(l+m+1)(l+m+2)(l+m+3)(l+m+4)}{(2l+1)(2l+3)^2(2l+5)}}   Y_{l+2, m+2}-\nn\\
&\Big(\sqrt{\frac{(l+m+1)(l+m+2)(l-m)(l-m-1)}{(2l+1)^2(2l+3)^2}}    +  \nn\\
&\sqrt{\frac{(l+m+1)(l+m+2)(l-m)(l-m-1)}{(2l+1)^2(2l-1)^2}}  \Big) Y_{l, m+2}+\nn\\
&\sqrt{\frac{(l-m)(l-m-1)(l-m-2)(l-m-3)}{(2l+1)(2l-1)^2(2l-3)}}   Y_{l-2, m+2},
\eeqa

\beqa
&\sqrt{\frac{8 \pi}{3}} Y_{1-1} ~ \sqrt{\frac{8 \pi}{3}} Y_{1-1} ~  Y_{l, m} = \nn\\
&\sqrt{\frac{(l-m+1)(l-m+2)(l-m+3)(l-m+4)}{(2l+1)(2l+3)^2(2l+5)}}   Y_{l+2, m-2}-\nn\\
&\Big(\sqrt{\frac{(l+m)(l+m-1)(l-m+1)(l-m+2)}{(2l+1)^2 (2l+3)^2  }}    +  \nn\\
&\sqrt{\frac{(l+m)(l+m-1)(l-m+1)(l-m+2)}{(2l+1)^2 (2l-1)^2}}  \Big) Y_{l, m-2}+\nn\\
&\sqrt{\frac{(l+m)(l+m-1)(l+m-2)(l+m-3)}{(2l+1)(2l-1)^2 (2l-3)}}   Y_{l-2, m-2},
\eeqa

\beqa
&\sqrt{\frac{8 \pi}{3}} Y_{1+1} ~ \sqrt{\frac{8 \pi}{3}} Y_{1-1} ~  Y_{l, m} = \nn\\
&\sqrt{\frac{(l+m+1)(l+m+2)(l-m+1)(l-m+2)}{(2l+1)(2l+3)^2 (2l+5)}}   Y_{l+2, m}-\nn\\
&\Big(\sqrt{\frac{(l-m)^2(l-m-1)^2 }{(2l+1)^2 (2l-1)^2   }}    +  \nn\\
&\sqrt{\frac{(l+m+1)^2 (l+m+2)^2}{(2l+1)^2 (2l+3)^2}}  \Big) Y_{l, m}+\nn\\
&\sqrt{\frac{(l+m)(l+m-1)(l-m)(l-m-1)}{ (2l+1) (2l-1)^2(2l-3)}}   Y_{l-2, m},
\eeqa

\beqa
&\sqrt{\frac{4 \pi}{3}} Y_{10} ~ \sqrt{\frac{4 \pi}{3}} Y_{10} ~  Y_{l, m} = \nn\\
&\sqrt{\frac{(l+m+1)(l+m+2)(l-m+1)(l-m+2)}{(2l+1)(2l+3)^2 (2l+5)}}   Y_{l+2, m}+\nn\\
&\Big(\sqrt{\frac{(l+m+1)^2(l-m+1)^2 }{(2l+1)^2 (2l+3)^2   }}    +  \nn\\
&\sqrt{\frac{(l+m)^2 (l-m)^2}{(2l+1)^2 (2l-1)^2}}  \Big) Y_{l, m}+\nn\\
&\sqrt{\frac{(l+m)(l+m-1)(l-m)(l-m-1)}{(2l+1) (2l-1)^2(2l-3)}}   Y_{l-2, m}, 
\eeqa

\beqa
&\sqrt{\frac{4 \pi}{3}} Y_{10} ~ \sqrt{\frac{8 \pi}{3}} Y_{11} ~  Y_{l, m} = \nn\\
&\sqrt{\frac{(l+m+1)(l+m+2)(l+m+3)(l-m+1)}{(2l+1)(2l+3)^2 (2l+5)}}   Y_{l+2, m+1} - \nn\\
&\Big(\sqrt{\frac{(l+m+1) (l-m+1)^2  (l-m)}{(2l+1)^2 (2l+3)^2   }}    -  \nn\\
&\sqrt{\frac{(l+m)^2 (l+m+1) (l-m) }{(2l+1)^2 (2l-1)^2}}  \Big) Y_{l, m+1}-\nn\\
&\sqrt{\frac{(l+m)(l-m)(l-m-1)(l-m-2)}{(2l+1) (2l-1)^2(2l-3)}}   Y_{l-2, m+1} ,
\eeqa

\beqa
&\sqrt{\frac{4 \pi}{3}} Y_{10} ~ \sqrt{\frac{8 \pi}{3}} Y_{1-1} ~  Y_{l, m} = \nn\\
&\sqrt{\frac{(l+m+1)(l-m+1)(l-m+2)(l-m+3)}{(2l+1)(2l+3)^2 (2l+5)}}   Y_{l+2, m-1} - \nn\\
&\Big(\sqrt{\frac{(l+m) (l+m+1)^2  (l-m+1)}{(2l+1)^2 (2l+3)^2   }}    -  \nn\\
&\sqrt{\frac{(l+m)(l-m)^2  (l-m+1) }{(2l+1)^2 (2l-1)^2}}  \Big) Y_{l, m-1}-\nn\\
&\sqrt{\frac{(l+m)(l-m-1)(l+m-2)(l-m)}{(2l+1) (2l-1)^2(2l-3)}}   Y_{l-2, m-1}.
\eeqa
Expressing the electron coordinate's  in terms of the spherical harmonics:
\beqa
&&x+i y = r \sin \theta e^{\phi}= -r  \sqrt{\frac{8 \pi}{3}} Y_{11}, \nn\\
&&x-i y = r \sin \theta e^{-\phi}= r  \sqrt{\frac{8 \pi}{3}} Y_{1-1}, \nn\\
&&z= r \cos \theta = \sqrt{\frac{4 \pi}{3}} Y_{10},
\eeqa
and using the above identities one can obtain the matrix elements  
\beqa 
 \langle n^{'} , l\pm 2, m^{'} \vert  D_{ij} \vert  n, l, m \rangle  
\eeqa
and derive the general expressions   for graviton transition rates. Matrix elements vanish, unless 
\beqa
l^{'} = l \pm 2  ~~~~~~ \text{and} ~~~~~~  m^{'} =m, m\pm 1 , m \pm 2.
\eeqa
In particular,   $S_g(2s \rightarrow 1s) =S_g(2p \rightarrow 1s) = S_g(4s \rightarrow 1s) = S_g(4p \rightarrow 1s) =S_g(4f \rightarrow 1s) \equiv 0$ and for $3d \rightarrow 2s $, $4d \rightarrow 3s $ and $4f \rightarrow 3p $ we will get
 \beqa\label{spontaneous4}
&& \CS_g(3d \rightarrow 2s)=    \frac{2^{20}   }{3^{2} 5^{12}}  \frac{G m^2}{  \hbar c } \Big(\frac{ e^2}{ \hbar c} \Big)^4 \Big( \frac{m e^4}{2  \hbar^3} \Big),  \nn\\
&&\CS_g(4d \rightarrow 3s)=    \frac{2^{10}   3^2 43^2}{7^{13} 5}  \frac{G m^2}{  \hbar c } \Big(\frac{ e^2}{ \hbar c} \Big)^4 \Big( \frac{m e^4}{2  \hbar^3} \Big),  \nn\\
&&\CS_g(4f \rightarrow 3p)=    \frac{2^{17}   3^4 11^2}{7^{15} 5}  \frac{G m^2}{  \hbar c } \Big(\frac{ e^2}{ \hbar c} \Big)^4 \Big( \frac{m e^4}{2  \hbar^3} \Big).
\eeqa
 The graviton absorption rates are: 
 \beqa\label{absorption4}
&& \CD_g(1s \rightarrow 3d)=    \frac{3^4}{{\bf 2^9}}  \frac{G \pi^2}{   c^2 } ,  \nn\\
&& \CD_g(1s \rightarrow 4d)=    \frac{2^{24} 3^3}{5^{14}}  \frac{G \pi^2}{   c^2 } ,  \nn\\
&& \CD_g(2s \rightarrow 3d)=    \frac{2^{28} 3^{4}   }{5^{14}}  \frac{G \pi^2}{   c^2 } ,  \nn\\
&&\CD_g(3s \rightarrow 4d)=    \frac{2^{24}   3^8 43^2}{7^{16}}  \frac{G \pi^2}{    c^2 } ,  \nn\\
&&\CS_g(3p \rightarrow 4f )=    \frac{2^{31}   {\bf3^{10} }11^2}{7^{17} 5}   \frac{G \pi^2}{    c^2 }.
\eeqa

\subsection{ Absorption of gravitons in IGM}

 A typical spectrum of a quasar, shows a quasar continuum and emission lines, and the absorption lines produced by galaxies and intergalactic material that lie between the quasar and the observer. The hydrogen gas, in galaxies or between galaxies, which happens to lie between the (quasi-stellar object) QSO and observer, leaves its signature on the spectrum of the QSO in the form of absorption lines.  Any neutral hydrogen gas uniformly distributed in the intergalactic medium (IGM) would produce a smooth, continuous absorption lines in the spectra of distant sources, such as  QSOs \cite{GunnPeterson1965, Becker2001,Fan2006,2023A&A...677A..88B,  2025A&A...693A..60H,  Kashino_2023,heintz2023,  2024ApJ...962...24S,ning2026}.  
 
 The intensity $I_{\lambda,0}$  of the light of the wavelength $\lambda$ incident upon the cloud will be diminished due to the scattering on hydrogen atoms:
 \beqa\label{propagel}
 I_{\omega} = I_{\omega,0} e^{-\tau_{\omega}},
 \eeqa
 where $\tau_{\omega}$ is the optical depth:
 \beqa\label{optdepel}
 \tau_{\omega} = \sigma_{\omega} \CN_{\omega}.
 \eeqa
The cross section  $ \sigma_{\omega} $ describes the absorption of photons by bound-bound atomic transitions and $\CN_{\omega}$ is the column density of hydrogen-absorbing atoms.  The ratio of spectral intensities 
\beqa
 \tau_{\omega} = -\log(\frac{ I_{\omega}}{ I_{\omega,0}}) =  \sigma_{\omega} \CN_{\omega}
\eeqa
measures  the column density  $\CN_{\omega}$ of hydrogen atoms absorbing at a particular frequency. The cross section of photons 
 \beqa
 \sigma_{\gamma}(\omega)=\CD_{\gamma}(1s  \rightarrow np) \frac{\hbar \omega_{n1}}{c} \phi(\omega_{n1} -\omega), 
 \eeqa
 where $\phi(\omega)$ is a natural broadening function,  can be expressed in terms of the oscillator strength $f_{n1}$:  
 \beqa
  \sigma_{\gamma}(\omega)= 2\frac{\pi^2 e^2}{m c} f_{n1} \phi(\omega_{n1} -\omega).
 \eeqa
 The integrated optical depth at frequency $\omega_{n1}$ is
 \beqa
 \tau^{\gamma}_{n1} =   \frac{2 \pi^2 e^2}{m c} f_{n1}  \CN_{n1},
\eeqa
where $ \CN_{n1}$ is the column density of hydrogen atoms absorbing at the frequency $\omega_{n1}$.

In a similar way the absorption of gravitons by the hydrogen gas can be expressed  in terms of the cross section of gravitons:
 \beqa
 \sigma_{g}(\omega)=\CD_{g}(1s  \rightarrow nd) \frac{\hbar \omega_{n1}}{c} \phi(\omega_{n1} -\omega).  
 \eeqa
By using the expression for $\CD_{g}(1s  \rightarrow nd) $ given in  (\ref{absorption4})  one can obtain  
 \beqa\label{gravcrosssec}
 \sigma_{g}(\omega)=\frac{\pi^2 G m}{c} \Big(\frac{e^2}{\hbar c}\Big)^2 g_{n1} \phi(\omega_{n1} -\omega),  
 \eeqa
 where $g_{n1}$ is a corresponding 'gravitational oscillator strength' (\ref{gravoscistr}). The integrated gravitational depth at frequency $\omega_{n1}$ is
 \beqa
 \tau^g_{n1} =   \frac{ \pi^2 G m}{ c} \Big(\frac{e^2}{\hbar c}\Big)^2    g_{n1}  \CN_{n1}.
\eeqa
 The graviton oscillator strengths are:
\beqa\label{gravoscistr}
&&g_{31}=    \frac{3^2}{2^7}   ,  \nn\\
&&g_{41}=    \frac{2^{19} 3^4}{5^{13}}   ,  \nn\\
&&g_{32}=    \frac{2^{25} 3^2}{5^{13}}   ,  \nn\\
&&g^d_{43}=    \frac{2^{19} 3^6 43^2}{7^{15}}   ,  \nn\\
&&g^f_{43}=    \frac{2^{26} 3^7 11^2}{7^{16} 5} .
\eeqa



\bibliographystyle{mnras}
\bibliography{gravityatom.bib} 



\label{lastpage}
\end{document}